\documentclass[onecolumn,showpacs,preprintnumbers]{revtex4}
\usepackage{pifont}
\usepackage{subfigure}
\usepackage{epsfig}
\usepackage{CJK}
\usepackage{amsmath}
\usepackage{amsfonts}
\usepackage{amssymb}
\usepackage{color}
\usepackage{graphicx}
\usepackage{mathrsfs}
\usepackage[normalem]{ulem}
\usepackage{overpic}
\usepackage{xcolor}

\newcommand{\bea}{\begin{eqnarray}}
\newcommand{\eea}{\end{eqnarray}}

\newcommand\btd{\raise 2pt
\hbox{$\hat\bigtriangledown$}\hskip 1.5pt}
\newcommand\bt{\raise 2pt
\hbox{$\bigtriangledown$}\hskip 1.5pt}

\newcommand{\omits}[1]{}

\begin{document}
\title{Aschenbach effect and circular orbits in Schwarzschild black hole under the Generalized Uncertainty Principle}
\author{Fang Liu$^{a,b}$, Xiong-Ying Guo$^{a,b}$, Yu-Bo Ma$^{a,b}$, Yun-Zhi Du$^{a,b}$, Huai-Fan Li$^{b,c}$}
\thanks{Corresponding author.\\ E-mail address: fangliuphys@sxdtdx.edu.cn (Fang Liu),  yuboma.phy@gmail.com(Yu-Bo Ma), duyzh13@lzu.edu.cn (Yun-Zhi Du), huaifan.li@stu.xjtu.edu.cn (Huai-Fan Li).\\
Supported by the National Natural Science Foundation of China (Grant No. 12375050), the Natural Science Foundation of Shanxi Province (Grant No. 202303021211180, 202203021221209, 202203021221211, 202503021211241), the Program for the Innovative Talents of Higher Education Institutions of Shanxi (Grant No. 2024Q030), and the Doctoral Sustentation Fund of Shanxi Datong University.}

\affiliation{{\footnotesize $^a$ Department of Physics, Shanxi Datong University, Datong 037009, China}\\
{\footnotesize $^b$ Insitute of Theoretical Physics, Shanxi Datong University, Datong 037009,  China}\\
{\footnotesize $^c$ College of General Education, Shanxi College of Technology, Shuozhou 036000, China}}

\begin{abstract}
By examining the behavior of the angular velocity of timelike circular orbits, the Aschenbach effect, the phenomenon in which the orbital angular velocity increases with the radius coordinate,  is known to arise extensively in rapidly spinning black holes as seen by a zero angular-momentum observer, and it may be probed observationally through the high-frequency quasi-periodic oscillations of the X-ray flux. To find this effect in static and spherically symmetric black hole backgrounds, the presence of static point orbits and stable photon spheres serves as the indicator of the effect. In this paper we show that such an indicator can be naturally generated in a non-spinning background once quantum-gravitational corrections are taken into account. We construct the Schwarzschild spacetime metric under the influence of the Generalized Uncertainty Principle (GUP), and establish a GUP-geometry correspondence. With the corrected metric, we calculate the effective potential governing photon orbits and null geodesics and demonstrate how the GUP alters the photon behavior: the corrected spacetime is found to contain, within a certain interval, a stable photon sphere in addition to the unstable one. Since the stable photon sphere constitutes the indicator of the Aschenbach effect, we proceed to explore the effect in the GUP-corrected Schwarzschild spacetime and show that phenomena usually associated with rotating black holes can emerge in the corrected background purely due to the GUP. This provides a further example that the Aschenbach effect can survive in a non-spinning black hole background, and offers a new avenue for probing the fundamental properties of black holes through quantum-gravity-inspired modifications.
\end{abstract}

\maketitle

\section{Introduction}
Since general relativity first predicted black holes' existence, they have stood as one of the great puzzles within modern physics. Furthermore, they occupy a central position in understanding observable phenomena arising in strong-gravity environments, including black-hole shadows, gravitational lensing, and active galactic nuclei. Null and timelike geodesics provide an effective theoretical framework for describing these near black hole astrophysical manifestations \cite{VC-2009,VB-2002,KH-2009,SWW-2024}. Meanwhile, such observable phenomena open up opportunities to probe the intrinsic features of black holes as well as the nature of strong-field gravity.  Systematic investigations of orbital stability in the vicinity of Kerr black holes gradually emerged in the late 20th century. In 2004, Aschenbach discovered through numerical simulations that for test particles approaching the event horizon of a rapidly rotating Kerr black hole, the orbital velocity exhibits an anomalous decrease \cite{BA-2004,JK-2020,AV-2021}. This non-monotonic behavior is called the Aschenbach effect, which directly challenges the traditional Keplerian flow model commonly used in simplified accretion disk theory. Unlike quasi-periodic oscillations (QPOs), which typically require magnetohydrodynamic (MHD) simulations for accurate modeling \cite{ JPDV-2003, MVdK-1989,SAB-1991,AI-2011}, the Aschenbach effect is purely kinematic and arises directly from the Kerr geometry. Strict deductions derived from the Einstein field equations demonstrate that this effect stems from the interplay between gravitational attraction and the rotational contributions embedded in the Kerr metric \cite{MASA-2025a}. The Aschenbach effect constitutes a remarkable astrophysical realization of general relativity. As a definite strong-field prediction from Einstein's gravitational theory, its detection would serve to verify that spacetime properties around black holes agree quantitatively with the outputs of the field equations \cite{RPK-1963,JL-1918,BM-1984}.

In recent years, theoretical studies have pushed the Aschenbach effect of black holes into an even more surprising domain. Although it was traditionally believed to require a rapidly rotating black hole, new research has found that in certain more complex theoretical models, static (non-rotating) black holes may also exhibit the Aschenbach effect. The authors of Reference \cite{SWW-2024} found that the Aschenbach effect does indeed exist in dyonic black holes in quasi-topological electromagnetism. This provides the first example of the effect existing in a non-rotating black hole background. Moreover, it reveals an intriguing property that helps understanding black holes in nonlinear electrodynamics, namely, dyonic black holes in quasi-topological electromagnetism.
 The Aschenbach effect in non-rotating backgrounds is not tied to any single dynamical ingredient, but rather to a common geometric mechanism: each of these models introduces nonlinear or higher-derivative corrections to the metric function that generate an intricate radial profile of the effective gravitational field, thereby producing a non-monotonic angular-velocity profile. The models nevertheless differ substantially in the physical origin and status of these corrections. In massive gravity \cite{MASA-2025a,PKY-2025,MRA-2025}, the effect is driven by the graviton mass and the resulting Yukawa-type modification of the potential, with the parameter space constrained by the requirement that the solution remain free of pathologies. In higher-curvature theories such as 4D Einstein-Gauss-Bonnet \cite{MASA-2025b} and Einsteinian cubic gravity \cite{ZHA-2025}, the corrections arise from the geometric sector itself and are controlled by dimensionful coupling constants that are bounded by gravitational-wave and solar-system constraints, while the horizonless solutions of \cite{ZHA-2025} demonstrate that the effect survives even in the absence of an event horizon. In nonlinear electrodynamics \cite{SWW-2024,ES-2025}, by contrast, the effect originates in the matter sector, where the nonlinear field interactions backreact on the geometry and the relevant parameters are tied to the charge and magnetic structure of the solution.
It is worth noting that black hole thermodynamics is usually studied within the framework of semiclassical theory. When the black hole mass approaches the Planck scale, the traditional semiclassical approach is no longer applicable, and we must rely on a full quantum gravity theory. Reference \cite{IC-2023} studies the phenomenological consequences of a certain underlying quantum gravity theory, which is one approach to exploring quantum gravity effects at these scales. The generalized uncertainty principle (GUP) \cite{ KN-2012,MM-1993,AFA-2009,LM-2013,BM-2011,EB-2024,RB-2010,SH-2013,SJ-2026a} is one such approach, and its advantage lies in being sufficiently universal to be compatible with various quantum gravity theories. Within this framework, the Bekenstein entropy and Hawking temperature of a black hole during the final stage of evaporation are modified \cite{RJA-1999}. Due to these modifications, a black hole does not completely evaporate during the evaporation process, and its final state is a remnant on the order of the Planck mass \cite{RB-2010}.

The function considering the GUP correction to the Hawking temperature is directly related to the modified spacetime metric, and thereby to the effective matter sector originating from the GUP. It is a quantum-gravitational, Planck-suppressed modification encoded in a single dimensionless parameter $\bar \alpha$, which is not fixed by any classical coupling but is instead bounded, in principle, by table-top and astrophysical tests of the generalized uncertainty principle. Within the framework of general relativity, starting from the first law of black hole thermodynamics, we construct a GUP-corrected extended function, the metric function, which preserves the horizon radius of the Schwarzschild black hole unchanged, while precisely reproducing the corresponding GUP-affected temperature through the surface gravity. On this basis, we discuss the Aschenbach effect in the GUP-deformed Schwarzschild spacetime.

The structure of this paper is organized as follows. In Section \ref{metric}, we present the metric function affected by the GUP and verify the energy conditions of the modified metric. We discuss the positions of stable and unstable photon spheres given by the deformed Schwarzschild spacetime, as well as the conditions for the existence of a stable photon sphere.  In Section \ref{effective matter}, we discuss the energy conditions in the deformed Schwarzschild spacetime. In Section \ref{Asch}, under the condition of the existence of a stable photon, we study the Aschenbach effect in the deformed Schwarzschild spacetime. Concluding remarks and a detailed discussion of the findings are presented in Section \ref{conslusion}. We use the units $G= \hbar=k_B=c=1$ throughout this paper.

\section{Optical characteristics of GUP-deformed black holes}\label{metric}
The GUP-corrected Hawking temperature is given by \cite{DFG-2016,ZWF-2017,PB-2018,DFG-2017,SG-2021}
\begin{equation}
{{T}_{GUP}}=\frac{m_{p}^{2}{{c}^{2}}}{8\pi {{k}_{b}}M}\left( \frac{4}{2+\sqrt{4-\alpha \tfrac{m_{p}^{2}}{{{M}^{2}}}}} \right)={{T}_{H}}\left( \frac{4}{2+\sqrt{4-\alpha \tfrac{m_{p}^{2}}{{{M}^{2}}}}} \right), \label{Tg}
\end{equation}
where ${{T}_{H}}={{T}_{p}}\left( \frac{{{m}_{p}}}{8\pi M} \right)=\frac{{{c}^{3}}\hbar }{8\pi G{{k}_{B}}M}$ stands for the standard Hawking temperature, recovered consistently as $\alpha \to 0$. ${{T}_{p}}={{m}_{p}}{{c}^{2}}/{{k}_{B}}$ and $m_{p}^{2}=\hbar c/G$ correspond to the Planck temperature and Planck mass.

Considering the stationary spherical symmetry of spacetime, we introduce the line element of a GUP-deformed Schwarzschild black hole with horizon temperature in the form
\begin{equation}
d{{s}^{2}}=-{{f}_{GUP}}(r,\alpha )d{{t}^{2}}+f_{GUP}^{-1}(r,\alpha )d{{r}^{2}}+{{r}^{2}}(d{{\theta }^{2}}+{{\sin }^{2}}\theta d{{\varphi }^{2}}). \label{gds}
\end{equation}

In recent years, the effects of the generalized uncertainty principle (GUP) on the thermodynamic properties of black holes have been investigated from various perspectives \cite{ NJLSL-2021,EA-2025,SM-2021,MAA-2020}. References \cite{HLZ-2026a,HLZ-2026b} proposed a deformed Schwarzschild metric modified by the GUP while keeping the mass and horizon radius of the Schwarzschild black hole unchanged. This approach preserves the algebraic structure of the Schwarzschild solution and modifies the radial dependence of the gravitational potential to incorporate short-distance GUP corrections.
First, according to the relationship between the surface gravity of a black hole and its radiation temperature \cite{DP-2023,TM-2007,PKD-2023}, ${{f}_{GUP}}(r,\alpha )$ must be satisfied the condition
\begin{equation}
{{\left. \frac{d{{f}_{GUP}}(r,\alpha )}{4\pi dr} \right|}_{r={{r}_{+}}}}={{T}_{GUP}}.  \label{Tgp}
\end{equation}
Second, the location of the black hole event horizon $r_+$ satisfies ${{f}_{GUP}}({{r}_{+}},\alpha )=0$. Under these two constraints, the deformed metric of a Schwarzschild black hole under the influence of the GUP to be \cite{AA-2026a,AA-2026b,SJ-2026b,FL-2026}:
\begin{equation}
{{f}_{GUP}}(r,\alpha )=\kappa f(r).\label{fg}
\end{equation}
When considering the generalized uncertainty principle, in Refs. \cite{DFG-2016,ZWF-2017,PB-2018,DFG-2017,SG-2021} the variable $\Delta x$ is given as $\Delta x=r_+$, where $r_+$ denotes the black hole event horizon. We extend $\Delta x$ beyond the horizon by setting $\Delta x=r$. Then the correction factor $ \frac{4}{2+\sqrt{4-\alpha \frac{m_{p}^{2}}{{{M}^{2}}}}}$ for the GUP-modified temperature on the black hole event horizon can be written in the form $\frac{2}{1+\sqrt{1-\alpha \frac{m_{p}^{2}}{{{r}^{2}}}}}$, when $r=r_+$, this coefficient reduces back to $ \frac{4}{2+\sqrt{4-\alpha \frac{m_{p}^{2}}{{{M}^{2}}}}}$.
Thus, the $\kappa$ in Eq.\ref{fg} is defined as $\kappa =\frac{2}{1+\sqrt{1-\alpha \frac{m_{p}^{2}}{{{r}^{2}}}}}$, $f(r)=1-\frac{2M}{r}$.

\begin{figure}[!htp]
 \includegraphics[width=4.5cm,height=3.5cm]{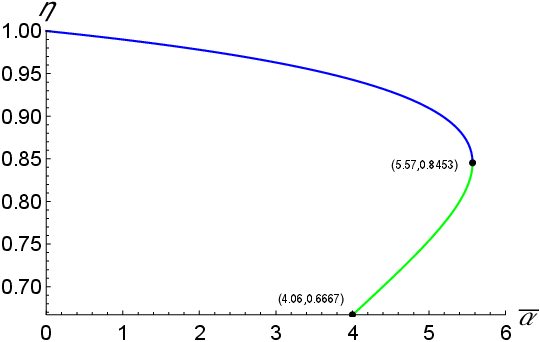}
 \caption{The $\eta-\bar{\alpha } $ curves for $M=1$ and $m_{p}^{2}= 1$. }\label{Fig.s1}
\end{figure}

We set $r_{ps}=3M\eta$ , $\alpha =\frac{{{M}^{2}}}{m_{p}^{2}}\bar{\alpha }$, thus $\kappa =\frac{2}{1+\sqrt{1-\tfrac{\bar \alpha}{{9{\eta}^{2}}}}}$, $\eta$ is a real constant, as $\bar\alpha=0$, the spacetime reduces to the Schwarzschild spacetime, with $\kappa=1$.
The position of the photon sphere for the deformed Schwarzschild spacetime satisfies \cite{YS-2025,CKQ-2022,XXZ-2026a,XXZ-2026b,CKQ-2020,HLZ-2026a,HLZ-2026b,XYG-2026,QRX-2026}
\begin{equation}
{{r}_{ps}}{{f}_{GUP}}'({{r}_{ps}},\bar{\alpha })-2{{f}_{GUP}}({{r}_{ps}},\bar{\alpha })=0, \label{rf0}
\end{equation}
solving Eq. (\ref{rf0}) gives the relationship between $\eta$ and $\bar{\alpha }$, as shown in the Fig. \ref{Fig.s1}.

As illustrated in Fig. \ref{Fig.s1},  Eq. (\ref{rf0}) governs the position of photons, possesses only one root outside the black hole horizon as $0<\bar{\alpha }<4.06$, corresponding to an unstable photon sphere in the spacetime. Within $4.06<\bar{\alpha }<5.57$, Eq. (\ref{rf0}) yields two real roots: one for the stable photon orbit (Green line) and another for the unstable (Blue line) shown in Fig. \ref{Fig.s1}. When $\bar{\alpha }=5.57$, there exists a single real root, Eq. (\ref{rf0}) has no real roots for $\bar{\alpha }>5.57$.

\begin{figure}[!htp]
 \includegraphics[width=4.5cm,height=3.5cm]{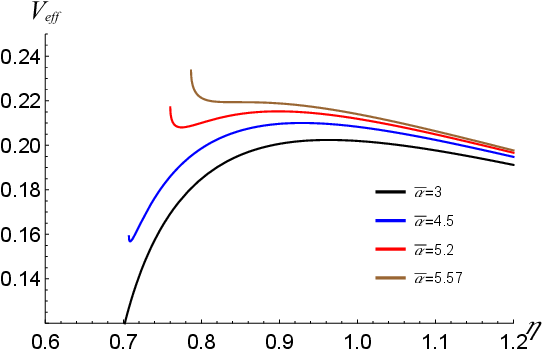}
 \caption{The effective potential ${V}_{eff}-\eta $ curves for different values of $\bar{\alpha }$. }\label{Fig.V1}
\end{figure}

The effective potential governing light rays is defined as
\begin{equation}
{{V}_{eff}}=\frac{\sqrt{{{f}_{GUP}}(r_{ps},\alpha )}}{r_{ps}}=\frac{\sqrt{\kappa \left( 1-\frac{2}{3\eta } \right)}}{3M\eta }.\label{V1}
\end{equation}
From Eq. (\ref{V1}), we obtain the curve of the effective potential ${V}_{eff}$ as a function of $\eta$, as shown in Fig. \ref{Fig.V1}.

It shows that the potential possesses two extremum points, corresponding to the stable and unstable photon spheres, respectively. The radius of the unstable photon sphere is larger than that of the stable one. When $0<\bar{\alpha }<4.06$, the potential exhibits only one unstable extremum point, which corresponds to a single unstable photon sphere radius. When $\bar{\alpha }=5.57$, the positions of the stable and unstable photon spheres coincide, yielding the critical point.

\section{ Effective matter sector of GUP origin}\label{effective matter}

The GUP-modified Schwarzschild black hole may be interpreted to yield an effective matter sector. The the components of the Einstein tensor $G_{\mu}^{\nu}$ can be calculated form the metric (\ref{fg}). As shown in Ref. \cite{AE-2025}
\begin{eqnarray}
&G_{t}^{t}&=G_{r}^{r}=\frac{1}{r}\frac{df_{GUP}(r,\alpha )}{dr}+\frac{f_{GUP}(r,\alpha )-1}{{{r}^{2}}}, \label{gtt1}\\
&G_{\theta }^{\theta }&=\frac{{{d}^{2}}f_{GUP}(r,\alpha )}{2d{{r}^{2}}}+\frac{1}{r}\frac{df_{GUP}(r,\alpha )}{dr}. \label{gbb1}
\end{eqnarray}
Substituting Eq. (\ref{fg}) into Eqs. (\ref{gtt1}) and (\ref{gbb1}), we obtain
\begin{eqnarray}
&G_{t}^{t}&=G_{r}^{r}=\frac{4}{\bar{\alpha }{{M}^{2}}}\left[ 1-\frac{1-\tfrac{{\bar{\alpha}}}{18{{\eta }^{2}}}}{\sqrt{1-\tfrac{{\bar{\alpha }}}{9{{\eta }^{2}}}}} \right]\left( 1-\frac{2}{3\eta } \right)+\frac{1}{9{{M}^{2}}{{\eta }^{2}}}\left( \frac{1-\sqrt{1-\tfrac{{\bar{\alpha}}}{9{{\eta}^{2}}}}}{1+\sqrt{1-\tfrac{{\bar{\alpha }}}{9{{\eta }^{2}}}}} \right), \label{gtt2}\\
&G_{\theta }^{\theta }&=\frac{2}{\bar{\alpha }{{M}^{2}}\sqrt{1-\tfrac{{\bar{\alpha}}}{9{{\eta}^{2}}}}}
\left[\left(\sqrt{1-\tfrac{{\bar{\alpha }}}{9{{\eta }^{2}}}}-1+\tfrac{{\bar{\alpha}}}{18{{\eta}^{2}}}+\frac{{{(\bar{\alpha})}^{2}}}{2{{(3\eta)}^{4}}(1-\tfrac{{\bar{\alpha}}}{9{{\eta}^{2}}})} \right)\left(1-\frac{2}{3\eta}\right)+2\left(\sqrt{1-\tfrac{{\bar{\alpha}}}{9{{\eta}^{2}}}}-1+\tfrac{{\bar{\alpha}}}{18{{\eta }^{2}}} \right) \right].~~~~~~~ \label{gbb2}
\end{eqnarray}
Using Einstein's equations (\ref{gtt1}) and (\ref{gbb1}), we consider an energy-momentum tensor of the form $T_{\nu }^{\mu }=diag\left( -\rho (r), {{p }_{r}}(r){{p}_{t}}(r), { {p }_{t}}(r) \right)$ for the analysis of energy conditions. For such an energy-momentum tensor, the null energy condition (NEC), weak energy condition (WEC), strong energy condition (SEC), and dominant energy condition (DEC) are presented in Refs. \cite{HLZ-2026b,AE-2025,AS-2026,WDG-2023}:

NEC:$\rho +{{p }_{i}}\ge 0$ ($i=r,t$);

WEC:$\rho \ge 0$ and the NEC;

SEC:$\rho +{{p }_{r}}+2{{p }_{t}}\ge 0$ and the NEC;

DEC: $\rho \ge \left| {{p }_{i}} \right|$, i.e., $\rho \ge 0$ and $\rho + p _{i} \ge 0$.

Since
\begin{equation}
G_{t}^{t}=8\pi T_{t}^{t}=-8\pi \rho (r),~~~G_{r}^{r}=8\pi T_{r}^{r}=8\pi {{p }_{r}}(r),~~~G_{\theta }^{\theta }=8\pi T_{\theta }^{\theta }=8\pi {{p }_{t}}(r),\label{g3}
\end{equation}
one can readily see that $\rho (r)+{{p }_{r}}(r)=0$ is satisfied everywhere.

\begin{figure*}[!htb]
\subfigure[]{\includegraphics[width=5cm,height=4.5cm]{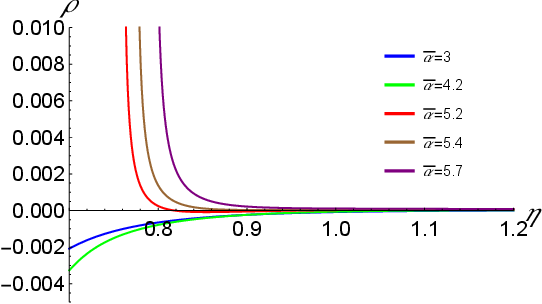}}~~
\subfigure[]{\includegraphics[width=5cm,height=4.5cm]{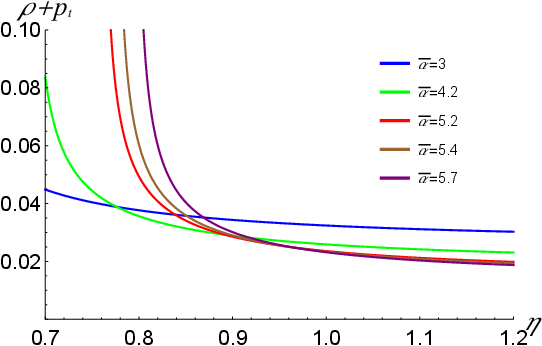}}~~
\subfigure[]{\includegraphics[width=5cm,height=4.5cm]{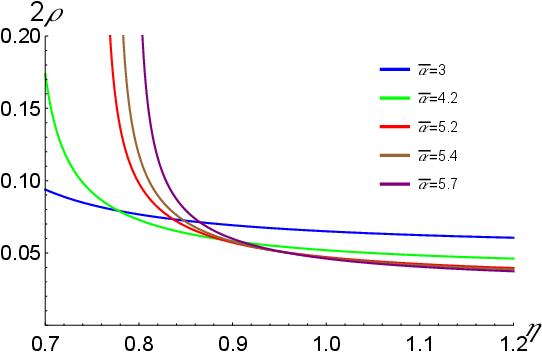}}
\vskip -1mm \caption{The energy-condition variations versus $\eta$ curves for different values of $\bar{\alpha}$.}\label{Fig.tho}
\end{figure*}

The energy-condition variations versus $\eta$ are plotted in Fig. \ref{Fig.tho}.

As illustrated in Fig. \ref{Fig.tho}, for the deformed Schwarzschild spacetime, the weak energy condition (WEC) is satisfied when $\bar{\alpha }\ge 5.2$, $\rho \ge 0$. For another parameter regime, $0<\bar{\alpha }<5.2$, the WEC holds as $\eta >1$, whereas it is violated as $\eta <1$, $\rho <0$. The null energy condition (NEC) $\rho +{{p }_{i}}\ge 0, i=1,2,3.$ is satisfied throughout the entire spacetime. The strong energy condition (SEC) also holds globally. Owing to ${{p }_{t}}>\rho $, the dominant energy condition is violated.

From the above analysis, the radial pressure approaches zero from negative values as $\bar{\alpha }\ge 5.2$. For $0<\bar{\alpha }<5.2$, the radial pressure is positive and tends to zero within $\eta >1$, the tangential pressure remains positive everywhere, with $\left| \rho  \right|\ne {{p }_{t}}$. Such stress-energy configurations cannot be realized by ordinary classical matter, and they originate from the quantum-gravitational effects induced by the GUP modified Schwarzschild metric. Consequently, partial violations of the standard energy conditions are not pathological. Instead, they indicate the presence of an effective non-classical source that sustains the modified horizon geometry \cite{AA-2026a}.

\section{Aschenbach effect of the GUP-modified Schwarzschild spacetime}\label{Asch}

The Aschenbach effect \cite{BA-2004,JK-2020,AV-2021} describes the non-monotonic variation of the angular velocity of timelike circular orbits (TCOs) with radial distance in black hole spacetimes. For zero-angular-momentum observers (Bardeen observers), this effect has been extensively investigated in the context of rapidly rotating black holes \cite{RPK-1963,JL-1918,BM-1984,BA-2004,JK-2020,AV-2021,JPDV-2003, MVdK-1989,SAB-1991,AI-2011,MASA-2025a,ZS-2005,AM-2007,ZS-2011,AT-2016}. Recent studies have further explored the existence of the Aschenbach effect in static and spherically symmetric black holes, confirming that this phenomenon can also emerge in certain non-rotating black hole backgrounds \cite{SWW-2024, MASA-2025a,PKY-2025,MASA-2025b,ES-2025,MRA-2025}. Nevertheless, all previously reported static TCO configurations rely on spacetime rotation, electric charge, or additional matter field contributions. Whether such orbits can purely exist in a static, uncharged, and purely gravitational framework of the GUP-deformed Schwarzschild spacetime remains an open question. In this section, we analyze the Aschenbach effect emerging in the GUP-modified deformed Schwarzschild spacetime.

\begin{figure*}[!!htb]
\subfigure[]{\includegraphics[width=5cm,height=4.5cm]{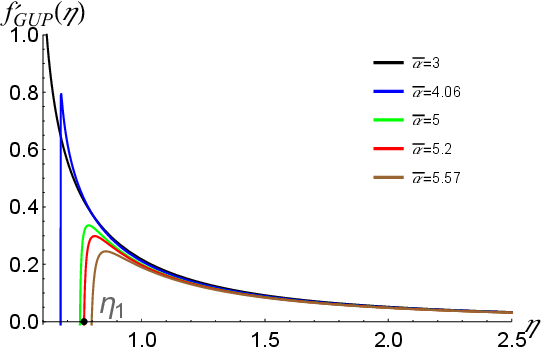}}~~
\subfigure[]{\includegraphics[width=5cm,height=4.5cm]{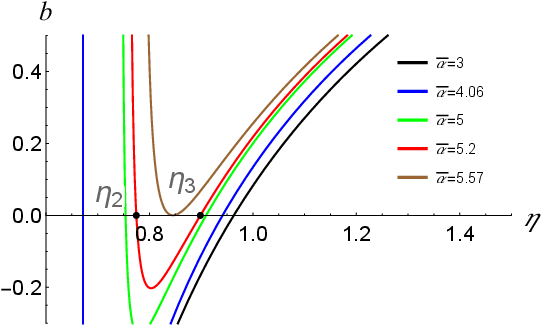}}~~
\subfigure[]{\includegraphics[width=5cm,height=4.5cm]{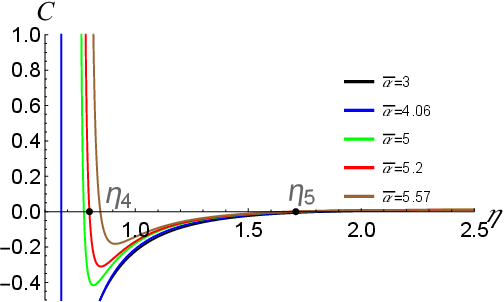}}
\vskip -1mm \caption{The $f{{'}_{GUP}}(r)$, $b=2{{f}_{GUP}}(r)-rf{{'}_{GUP}}(r)$, and $C=(3{{f}_{GUP}}f{{'}_{GUP}}-2rf{{'}^{2}}_{GUP}+r{{f}_{GUP}}f'{{'}_{GUP}})$ versus $\eta$ curves for different values of $\bar{\alpha}$.}\label{Fig.rf}
\end{figure*}

From Eq. (\ref{fg}), the effective potential of particles in the deformed Schwarzschild spacetime  is given by \cite{SWW-2024,CKQ-2025a,XXZ-2026a,XXZ-2026b,CKQ-2020}
\begin{equation}
{{V}_{eff}}=\left( \frac{{{l}^{2}}}{{{r}^{2}}}+1 \right){{f}_{GUP}}-{{E}^{2}}.\label{vg}
\end{equation}
For a massive test particle circling the black hole, the angular velocity observed by a distant static observer reads:
\begin{equation}
\Omega =\frac{{\dot{\phi }}}{\dot{t}}=\frac{{{f}_{GUP}}l}{{{r}^{2}}E}.\label{omega}
\end{equation}
The necessary condition for stable timelike circular orbits (TCOs) is given by:
\begin{equation}
{{V}_{eff}}=0,~~~~  V{{'}_{eff}}=0, \label{vcon}
\end{equation}
where the prime stands for differentiation with respect to $r$. For a given radius at which a TCO exists, the associated energy and angular momentum can be solved from Eq. (\ref{vcon}) \cite{VC-2009,SWW-2024}
\begin{equation}
E=\frac{\sqrt{2}{{f}_{GUP}}}{\sqrt{2{{f}_{GUP}}-rf{{'}_{GUP}}}},~~~~  l={{r}^{3/2}}\frac{\sqrt{f{{'}_{GUP}}}}{\sqrt{2{{f}_{GUP}}-rf{{'}_{GUP}}}}.\label{el}
\end{equation}
Owing to spherical symmetry, the angular momentum of a TCO is invariant under $l\leftrightarrow -l$. Accordingly, we only consider its positive valued solution. Furthermore, stable and unstable TCOs correspond to positive and negative values of $V'{{'}_{eff}}$, respectively, where
\begin{equation}
V'{{'}_{eff}}=\frac{2{{f}_{GUP}}(3{{f}_{GUP}}f{{'}_{GUP}}-2rf{{'}^{2}}_{GUP}+r{{f}_{GUP}}f'{{'}_{GUP}})}{r(2{{f}_{GUP}}-rf{{'}_{GUP}})}.\label{v2}
\end{equation}
Let $C=(3{{f}_{GUP}}f{{'}_{GUP}}-2rf{{'}^{2}}_{GUP}+r{{f}_{GUP}}f'{{'}_{GUP}})$, the existence of TCOs requires the denominator in Eq. (\ref{v2}) to be positive. This yields the following criterion:
a TCO is stable if $C>0$, a TCO is unstable if $C<0$. For the marginally stable circular orbit, the condition $V'{{'}_{eff}}=0$ leads to $C=0$.
This special marginally stable circular orbit represents the innermost stable circular orbit, namely the smallest radius stable circular orbit that can be continuously connected to spatial infinity via a family of stable TCOs \cite{SWW-2024,SWW-2023}.
Since ${{f}_{GUP}}(r)$ must be real, the following condition needs to be satisfied:
\begin{equation}
f{{'}_{GUP}}(r)>0,~~~~~  2{{f}_{GUP}}(r)-rf{{'}_{GUP}}(r)>0. \label{fgrg0}
\end{equation}
We display the behavior of $f{{'}_{GUP}}(r)$, $2{{f}_{GUP}}(r)-rf{{'}_{GUP}}(r)$, and $C=(3{{f}_{GUP}}f{{'}_{GUP}}-2rf{{'}^{2}}_{GUP}+r{{f}_{GUP}}f'{{'}_{GUP}})$ as functions of $\eta$ in Fig. \ref{Fig.rf}.

According to the preceding discussion, the regions  where the curves in Fig. \ref{Fig.rf} $(a)$ and $(b)$ are positive correspond to the domains where TCOs exist. In Fig. \ref{Fig.rf} $(c)$ , the region between the two zero points characterizes unstable TCOs, whereas the region outside this interval corresponds to stable TCOs.

We now turn to the Aschenbach effect of the GUP-corrected Schwarzschild black hole. Substituting the modified metric Eq. (\ref{fg}) into Eq. (\ref{omega}), we obtain
\begin{equation}
{{\Omega }_{co}}=\frac{\sqrt{f{{'}_{GUP}}(r,\alpha)}}{\sqrt{2}r}=2\frac{\sqrt{\left( 3\eta -1 \right)\left( \sqrt{1-\tfrac{{\bar{\alpha }}}{9{{\eta }^{2}}}}-1 \right)+\tfrac{{\bar{\alpha }}}{6\eta }}}{\sqrt{6\eta }\sqrt{\bar{\alpha }\sqrt{1-\tfrac{{\bar{\alpha }}}{9{{\eta }^{2}}}}}}.\label{omega1}
\end{equation}

\begin{figure*}[!!htb]
\subfigure[]{\includegraphics[width=5cm,height=4.5cm]{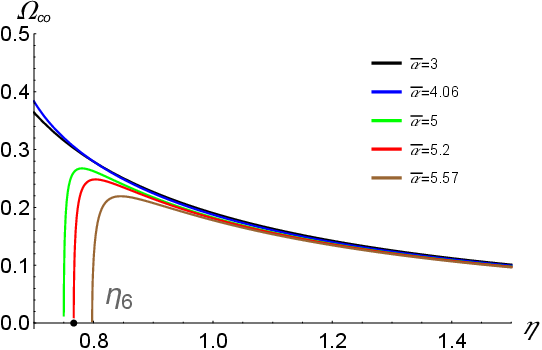}}~~~~~
\subfigure[]{\includegraphics[width=5cm,height=4.5cm]{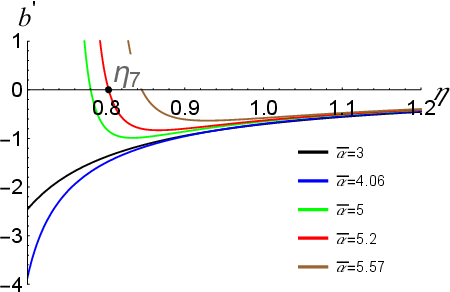}}
\vskip -1mm \caption{The variations of the angular velocity ${\Omega }_{co}$ and its derivative $\Omega {{'}_{co}}$ with respect to $\eta$ curves for different values of $\bar{\alpha}$.}\label{Fig.omega }
\end{figure*}

Eq. (\ref{omega1}) directly relates the angular velocity to the metric functions and their derivatives. For standard black holes in general relativity, such as the Schwarzschild solution, the angular velocity decreases monotonically with increasing radial radius, exhibiting behavior qualitatively similar to the Newtonian Keplerian expectation. Nevertheless, this monotonic property can be broken in the GUP-modified Schwarzschild spacetime. To identify whether the Aschenbach effect occurs, we need to examine the derivative with respect to the radial coordinate.

\begin{equation}
\Omega {{'}_{co}}=\frac{rf'{{'}_{GUP}}-f{{'}_{GUP}}}{2\sqrt{2{{r}^{3}}}\sqrt{f{{'}_{GUP}}(r)}}.\label{omega2}
\end{equation}
If there exists a radial region where , i.e., the angular velocity increases with radius, the Aschenbach effect takes place. Under the condition $r>2M$, the expression $2\sqrt{2}{{r}^{3}}\sqrt{f{{'}_{GUP}}(r)}>0$, so $\Omega {{'}_{co}}>0$  reduces to
\begin{equation}
rf'{{'}_{GUP}}-f{{'}_{GUP}}>0.\label{2f}
\end{equation}
Previous work has verified the existence of at least one unstable photon sphere (light ring) in asymptotically flat spacetimes \cite{SWW-2020,CKQ-2025b}. When multiple photon spheres emerge, at least one stable photon sphere is guaranteed. To facilitate our discussion, we define the function
\begin{equation}
b=2{{f}_{GUP}}(r,\bar{\alpha },)-r{{f}'_{GUP}}(r,\bar{\alpha }). \label{b}
\end{equation}
Evidently, this function $b$ vanishes at photon sphere radii. Furthermore, it yields positive $b{'}>0$ (negative $b{'}<0$) values for unstable (stable) photon spheres. Focusing on the stable photon sphere, one obtains the required near sphere relation
\begin{equation}
b'=f{{'}_{GUP}}-rf'{{'}_{GUP}}<0.  \label{b1}
\end{equation}
or
\begin{equation}
rf'{{'}_{GUP}}-f{{'}_{GUP}}>0. \label{b2}
\end{equation}
Which is identical to condition (\ref{omega2}). Hence, positivity can be achieved near stable photon spheres, implying the presence of the Aschenbach effect. It is also worth emphasizing that the quantity stays finite at photon sphere locations, even though the energy and angular momentum diverge there \cite{SWW-2024}.
The variations of the angular velocity ${\Omega }_{co}$ and its derivative $\Omega {{'}_{co}}$ with respect to $\eta$ are presented in Fig. \ref{Fig.omega }.

To identify the parameter region where the Aschenbach effect takes place in the GUP-modified Schwarzschild spacetime, we tabulate relevant quantities for different values of  in Table \ref{table1}.

\begin{table}[!htbp]
\centering
\vskip -1mm \caption{The numeric results of $\eta$ with fixed $\bar{\alpha}$ in the black hole region ($f{{'}_{GUP}}>0$), the stable ($b>0$, $ C>0 $)and unstable photon-sphere regions ($b>0$, $C<0 $), the region of positive angular velocity ( $ {\Omega }_{co}>0$), and the region of positive angular-velocity slope ($b{'}>0$)}
\begin{tabular}{c|c|c|c|c|c|c}  
    \hline
   $\bar{\alpha }$ & $f{{'}_{GUP}}>0$ & $b>0$ & $C>0 $ (stable) & $C<0$(unstable) & $ {\Omega }_{co}>0$ & $b{'}>0$ \\
  \hline
   $4.06$ & $\eta>\eta_1=0.6716  $ & $ \eta<\eta_2=0.6716 $ & $\eta<\eta_4=0.6702$ & $0.6702<\eta<1.7922$ &  &  \\
     &  & $\eta>\eta_3=0.9413$ & $\eta>\eta_5=1.7922$ &  &  &  \\
  \hline
   $5.2$ & $\eta>\eta_1=0.7666  $ & $ \eta<\eta_2=0.7746 $ & $\eta<\eta_4=0.7969$  & $0.7969<\eta<1.7104$ & $ \eta>\eta_6=0.7678$ & $\eta<\eta_7=0.8032 $ \\
    &  & $\eta>\eta_3=0.8985$ & $\eta>\eta_5=1.7104$ &  &  &  \\
  \hline
  $5.57$ & $\eta>\eta_1=0.7975  $ & $ \eta>\eta_2=\eta_3=0.8453 $ & $\eta<\eta_4=0.8454$  & $0.8454<\eta<1.6751$ & $ \eta>\eta_6=0.7975$ & $\eta<\eta_7=0.8453 $ \\
    &  & &  $\eta>\eta_5=1.6751$ &  &   \\
  \hline
\end{tabular} \label{table1}
\end{table}

For $\bar{\alpha }=4.06$, the radii of the stable and unstable photon spheres are ${{\eta }_{1}}=0.67166$ and ${{\eta }_{2}}=0.94132$, respectively. The interval admitting TCOs according to Eq. (\ref{fgrg0}) is $\eta >0.94132$ , and the regions for stable TCOs are $\eta<0.67204$ or $\eta >1.7992$. No interval with positive slope emerges for ${\Omega }_{co}$, so the Aschenbach effect cannot occur outside the black hole event horizon. For $\bar{\alpha }=5.2$, the stable photon sphere radius is ${{\eta }_{1}}=0.77463$, while the unstable radius is ${{\eta }_{2}}=0.8982$. The TCO allowed intervals from Eq. (\ref{fgrg0})) are $\eta >0.8985$  or $0.76667<\eta <0.7747$ , and stable TCO regions read $\eta <0.796975$ or $\eta >1.7104$. The interval with positive slope of ${\Omega }_{co}$ is $0.7678<\eta <0.8032$; accordingly, the parameter range for the Aschenbach effect is $0.7678<\eta <0.7747$. At $\bar{\alpha }=5.57$, the stable and unstable photon spheres coincide at radius ${{\eta }_{1}}={{\eta }_{2}}=0.8453$. The TCO permitted interval given by Eq. (\ref{fgrg0})) is $\eta >0.7975$, and stable TCOs exist within $\eta <0.8454$ or $\eta >1.6751$. The interval of positive slope is $0.7975<\eta <0.8453$. Since this positive slope of ${\Omega }_{co}$ domain lies outside the region where TCOs are allowed, the Aschenbach effect is absent in the spacetime for this case.

\begin{figure*}[!!htb]
\subfigure[]{\includegraphics[width=5cm,height=4.5cm]{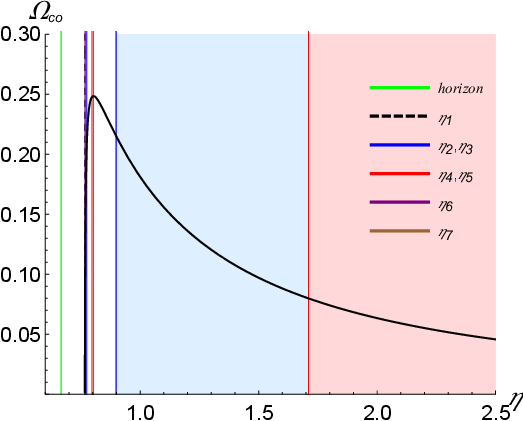}}~~
\subfigure[]{\includegraphics[width=5cm,height=4.5cm]{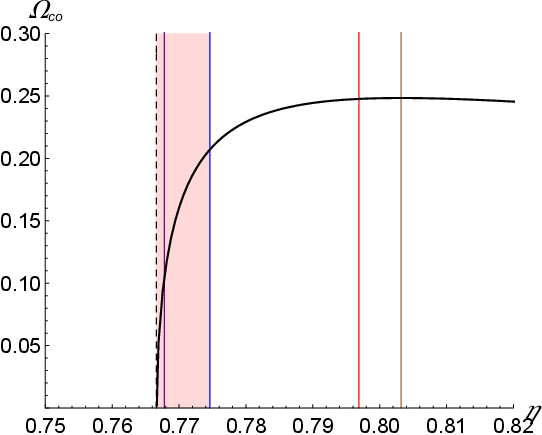}}
\vskip -1mm \caption{The orbital velocity $\Omega _{co}$ -$\eta$ curves for $M=1$ and $ m_{p}^{2}= 1$ and the values of $\eta$ under various conditions . The regions in light blue and red colors are for the unstable and stable TCO regions, respectively. (a) $\Omega _{co}$ vs. $\eta$. (b) Zooming a portion of (a) at $0.75<\eta<0.82$.} \label{Fig.tholine}
\end{figure*}

To illustrate the ranges of stable and unstable photon spheres, we present Fig. \ref{Fig.tholine}.

 The Brown mark the relevant parameter values $\eta$ as $\Omega {{'}_{co}}=0$. The red curve ($\eta_3$ ) indicates the innermost stable circular orbit (ISCO), and the green curve gives the location of the black hole event horizon.

\section{conclusion}\label{conslusion}

 The Aschenbach effect is known to occur for rapidly rotating black holes as seen by zero angular momentum observers. Recent investigations have revealed that this effect can also arise in non-rotating black holes under appropriate parameter conditions. In the present work, we aim to study this effect for distant observers in the GUP-deformed Schwarzschild spacetime. We find that the Aschenbach effect indeed exists when the correction parameter lies within a certain range $4.06<\bar{\alpha }<5.57$.

The physical mechanism behind the Aschenbach effect in the GUP-modified Schwarzschild spacetime differs from those of Kerr black holes and black holes sourced by nonlinear electrodynamics. For rotating black holes, the Aschenbach effect originates from the interplay among centrifugal force, gravitational attraction, and frame dragging effects. In nonlinear electrodynamics black holes, this effect stems from the radial dependence of the spacetime-geometry contribution induced by nonlinear magnetic fields \cite{SWW-2024,PKY-2025,MASA-2025b,ES-2025,MRA-2025}. Nonlinear terms contained in the metric functions can produce regions with intricate radial behavior of the effective gravity, which yields the non-monotonic angular-velocity profile characteristic of the Aschenbach effect. By contrast, in the GUP-deformed Schwarzschild spacetime, the effect originates from the parameter introduced by the generalized uncertainty principle.

We have demonstrated for the first time the occurrence of the Aschenbach effect as perceived by distant observers within the GUP-modified Schwarzschild background. This reveals an intriguing property of the Schwarzschild metric corrected by the generalized uncertainty principle. Reflecting profound modifications of spacetime geometry at the interface between quantum mechanics and gravity, the generalized uncertainty principle makes our work a new window for exploring quantum-gravity effects.

\end{document}